\documentclass[preprints,editorial,accept,pdftex,moreauthors]{Definitions/mdpi} 
\firstpage{1} 
\pubvolume{1}
\issuenum{1}
\articlenumber{0}
\pubyear{2026}
\copyrightyear{2026}
\datereceived{ } 
\daterevised{ } 
\dateaccepted{ } 
\datepublished{ } 
\hreflink{https://doi.org/} 

\Title{Measuring Black Hole Spins: Complementary Approaches Across the Electromagnetic and Gravitational-Wave Spectra}

\TitleCitation{Measuring Black Hole Spins}

\Author{Alejandro~C\'ardenas-Avenda\~no $^{1,*}$\orcidA{}, Javier~A.~Garc\'ia $^{2,3}$\orcidB{}, Delilah~E.~A.~Gates $^{4,5}$\orcidC{} and George~N.~Wong $^{6,7}$\orcidD{}}

\AuthorNames{Alejandro C\'ardenas-Avenda\~no, Javier A. Garc\'ia, Delilah E. A. Gates and George N. Wong}

\isAPAStyle{%
         }{%
        {
        \AuthorCitation{C\'ardenas-Avenda\~no, A.; Garc\'ia, J.A.; Gates, D.E.A.; Wong, G.N.}
        }
}

\address{%
$^{1}$ \quad Department of Physics, Wake Forest University, Winston-Salem, NC 27109, USA.\\
$^{2}$ \quad NASA Goddard Space Flight Center, Greenbelt, MD 20771, USA.\\
$^{3}$ \quad Cahill Center for Astronomy and Astrophysics, California Institute of Technology, Pasadena, CA 91125, USA.\\
$^{4}$ \quad Center for Astrophysics $|$ Harvard \& Smithsonian, 60 Garden Street, Cambridge, MA 02138, USA.\\
$^{5}$ \quad Black Hole Initiative at Harvard University, 20 Garden Street, Cambridge, MA 02138, USA.\\
$^{6}$ \quad School of Natural Sciences, Institute for Advanced Study, 1 Einstein Drive, Princeton, NJ 08540, USA.\\
$^{7}$ \quad Leinweber Forum for Theoretical Physics, Princeton University, Princeton, NJ 08544, USA.
}

\corres{Correspondence: cardenas@wfu.edu}

\abstract{Spin is a fundamental parameter of astrophysical black holes and one of the most informative quantities for linking their formation, growth, and evolution to their surrounding environments. In this Editorial, we introduce the six contributions to this Special Issue and outline why black hole spin matters, what each observational method is sensitive to, where the present measurements appear to agree or differ, and which systematic effects currently limit their interpretation. X-ray spectral analyses constrain spin in stellar-mass and supermassive black holes, typically assuming a geometrically thin, optically thick accretion disk. Gravitational waves constrain component spins and remnant spins in compact-binary mergers. Current observations predominantly sample stellar-mass binaries and already include mergers that produce intermediate-mass remnants. Future instruments will extend spin measurements across a wider intermediate-mass range and to massive black hole binaries. Radio observations, via very long baseline interferometry, have imaged horizon-scale emission and polarization of supermassive black holes surrounded by radiatively inefficient accretion flows. For magnetically arrested disk models, existing observations marginally disfavor low spin values for M87*, and future interferometric arrays are expected to provide tighter constraints on the spins of both M87* and Sgr~A*. X-ray studies often find high spins in accreting black holes, whereas for merging stellar-mass binaries the population distribution of the effective inspiral spin inferred from gravitational waves peaks near zero. Together, these methods can connect the spins of individual black holes to the histories of distinct populations.}

\keyword{black holes; black hole spin; accretion disks; gravitational waves; very long baseline interferometry; radio; X-rays} 

\begin{document}

\section{Introduction}

Black hole spin is one of the most informative quantities in black hole astrophysics, although it is also among the most difficult to measure~\cite{Reynolds:2020constraints}. In general relativity, the Kerr solution describes the exterior of an isolated, stationary, electrically neutral black hole in terms of its mass $M$ and angular momentum $\boldsymbol{J}$~\cite{Kerr:1963metric,Carter:1971degrees,Robinson:1975uniqueness}. The dimensionless spin parameter $a_\ast$ has magnitude $|a_\ast|=c|\boldsymbol{J}|/(GM^2)\leq1$, where $G$ is the gravitational constant and $c$ is the speed of light. In disk-based measurements, $a_\ast$ is often assigned a sign relative to the disk orbital angular momentum, with positive values for prograde rotation. Gravitational-wave studies often use $\chi$ for the same dimensionless magnitude. The spin sets the strength of frame dragging and shifts the radii and binding energies of circular orbits, including the innermost stable circular orbit (ISCO)~\cite{Bardeen:1972fi}.

This \href{https://www.mdpi.com/journal/galaxies/special_issues/503IKAWP7C}{Special Issue}\footnote{\url{https://www.mdpi.com/journal/galaxies/special_issues/503IKAWP7C}} is organized around three complementary routes for measuring black hole spin, each represented by two contributions. X-ray emission from radiatively efficient accretion flows connects the inner disk spectrum to the strong-field geometry~\cite{McClintock:2013cf,Reynolds:2013xray}; Garc\'ia et al.~\cite{Garcia:2026quality} and Sisk-Reyn\'es et al.~\cite{SiskReynes:2026demographics} address the reliability and the demographics of reflection-based measurements, respectively. Gravitational waves from compact-binary coalescences encode spin through binary dynamics and waveform morphology~\cite{Tiwari:2018gw,LIGO:2021gwtc3}; Biscoveanu~\cite{Biscoveanu:2026decade} reviews a decade of such measurements, and Isi~\cite{Isi:2026ringdown} focuses on the ringdown. Horizon-scale imaging uses brightness asymmetries, polarization structure, and, prospectively, photon-ring observables to probe the near-horizon regions of the supermassive black holes M87* and Sgr~A*~\cite{EHT:2019m87,EHT:2021pol,EHT:2022sgra,EHT:2024pol}; Palumbo~\cite{Palumbo:2026intensity} and Wong et al.~\cite{Wong:2026polarimetry} review the spin signatures in total-intensity and polarimetric images, respectively. This Editorial motivates the three approaches, places the six contributions in context, and summarizes the current observational landscape. 

\begin{figure*}
  \centering
  \includegraphics[width=\textwidth]{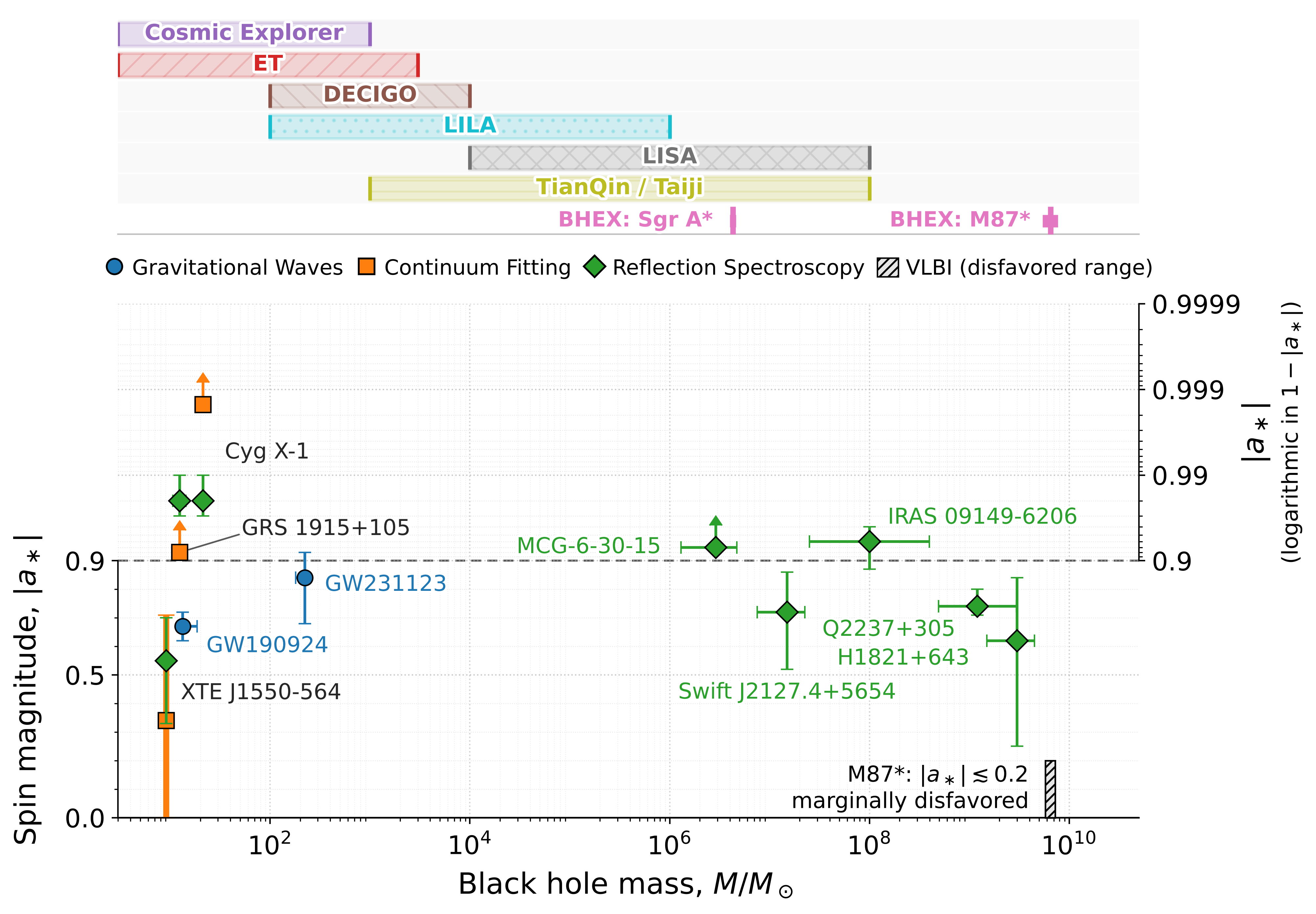}
    \caption{Landscape of black hole spin measurements and schematic mass domains for future observations.
  {\bf Lower panel:}
  Dimensionless spin magnitude $|a_\ast|$ versus black hole mass for selected results from gravitational waves (blue circles), X-ray continuum fitting (orange squares), and X-ray reflection spectroscopy (green diamonds). The left-hand scale is linear up to $|a_\ast|=0.9$. Above the dashed line, the right-hand ticks give $|a_\ast|$ with spacing logarithmic in $1-|a_\ast|$. Table~\ref{tab:spins} gives the adopted results, their confidence levels where available, and the sources. Each of the three X-ray binaries has a marker for each method. For XTE~J1550--564, the signed continuum-fitting interval crosses zero and is displayed as $0\leq|a_\ast|\leq0.71$, using the wider bar behind the reflection interval. Arrows start at published lower limits and have a fixed display length. The hatched box at M87* schematically marks the low-spin region disfavored by the Event Horizon Telescope asymmetry analysis under magnetically arrested disk (MAD) models. The underlying tests compare discrete spin values, and their $p$-values are given in Table~\ref{tab:spins}~\cite{EventHorizonTelescope:2026cny}.
  {\bf Upper panel:}
  The bands illustrate selected binary mass regimes relevant to Cosmic Explorer~\cite{Reitze:2019iox}, the Einstein Telescope (ET)~\cite{Punturo:2010zz}, DECIGO~\cite{Kawamura:2020pcg}, the Laser Interferometer Lunar Antenna (LILA)~\cite{Jani:2025lila}, LISA~\cite{LISA:2017pwj}, and TianQin and Taiji~\cite{Mei:2020lrl,Hu:2017mde}. Band endpoints and vertical locations are schematic. The underlying science studies use different binary mass definitions and observing assumptions. The gravitational-wave points below give source-frame remnant masses. The pink ticks mark the masses of Sgr~A* and M87*, the two main Black Hole Explorer (BHEX) spin targets~\cite{Johnson:2024bhex,GRAVITY:2021xju,EventHorizonTelescope:2019m87mass}. The horizontal extent of each pink tick represents the reported statistical and systematic mass uncertainties added in quadrature.}
\label{fig:SpinAll}
\end{figure*}

Figure~\ref{fig:SpinAll} presents selected sources as listed in Table~\ref{tab:spins} alongside schematic mass ranges for planned and proposed facilities. The spin axis is linear up to $|a_\ast|=0.9$ and logarithmic in $1-|a_\ast|$ above that value, which separates the measurements of rapidly spinning black holes. This choice follows the physics: the properties of the innermost orbits change most steeply near maximal spin. For example, in a zero-torque thin-disk model, the ideal radiative efficiency set by the binding energy at the prograde ISCO rises by about ten percentage points between $a_\ast=0$ and $0.9$ (from 5.7\% to 15.6\%), by about as much again between $a_\ast=0.9$ and $0.99$ (to 26.4\%), and by a further 5.7 points between $a_\ast=0.99$ and $0.998$ (to 32.1\%)~\cite{Bardeen:1972fi,Thorne:1974ve}.

The selection is representative, not comprehensive, and the values are a snapshot of an active field. For instance, since the workshop that led to this Special Issue, XRISM observations have yielded new reflection results for two of the sources shown. Draghis et al.~\cite{Draghis:2025cygx1} obtained $a_\ast\simeq0.98$ by fitting the broad Fe~K line in XRISM spectra of Cyg~X-1 with a relativistic reflection model, consistent with earlier reflection studies (another analysis of the same observation finds low spins with Comptonization-based reflection models and argues that the spin of Cyg~X-1 is strongly model dependent~\cite{Zdziarski:2026xrism}). For MCG--6-30-15, a joint time-resolved analysis of XRISM, NuSTAR, and XMM-Newton data gives $a_\ast>0.93$ at 95\% confidence for the lamppost model~\cite{Wilkins:2026mcg6}. The plotted values will continue to change as uncertainties shrink and more sources are measured.

\begin{table}[H]
\caption{Values plotted in Figure~\ref{fig:SpinAll}. The table gives the adopted masses and spin results, their sources, and the reported confidence levels where available. GW denotes gravitational waves (source-frame remnant mass and spin), CF denotes X-ray continuum fitting, RS denotes X-ray reflection spectroscopy, and VLBI denotes very long baseline interferometry. The M87* spin entry summarizes model tests.\label{tab:spins}}
\begin{tabular*}{\textwidth}{@{\extracolsep{\fill}}lllllll@{}}
\toprule
\textbf{Source} & \textbf{Method} & \boldmath{$M/M_\odot$} & \textbf{Ref.} & \boldmath{$a_\ast$} & \textbf{Level} & \textbf{Ref.}\\
\midrule
GW190924\_021846 & GW & $13.3^{+5.2}_{-1.0}$ $^{\rm a}$ & \cite{LIGOScientific:2020ibl} & $0.67\pm{0.05}$ & 90\% & \cite{LIGOScientific:2020ibl}\\
GW231123 & GW & $222^{+28}_{-42}$ $^{\rm a}$ & \cite{LIGOScientific:2025gup} & $0.84^{+0.08}_{-0.16}$ & 90\% & \cite{LIGOScientific:2025gup}\\
XTE~J1550--564 & CF & $9.10\pm0.61$ & \cite{Orosz:2011j1550} & $0.34^{+0.37}_{-0.45}$ $^{\rm h}$ & 90\% & \cite{Steiner:2011j1550}\\
 & RS & & & $0.55^{+0.15}_{-0.22}$ & 90\% & \cite{Steiner:2011j1550}\\
Cyg~X-1 & CF & $21.2\pm2.2$ & \cite{Miller-Jones:2021gwm} & $>0.9985$ & $3\sigma$ $^{\rm m}$ & \cite{Zhao:2021vbn}\\
 & RS & & & $0.98\pm0.01$ & $^{\rm i}$ & \cite{Draghis:2025cygx1}\\
GRS~1915+105 & CF & $12.4^{+2.0}_{-1.8}$ $^{\rm k}$ & \cite{Reid:2014grs1915} & $>0.92$ & $3\sigma$ $^{\rm n}$ & \cite{Reid:2014grs1915}\\
 & RS & & & $0.98\pm0.01$ & $1\sigma$ $^{\rm b}$ & \cite{Miller:2013grs1915}\\
MCG--6-30-15 & RS & $2.9^{+1.8}_{-1.6}\times10^{6}$ $^{\rm j}$& \cite{McHardy:2005mcg63015} & $>0.93$ & 95\% $^{\rm b,l}$ & \cite{Wilkins:2026mcg6}\\
Swift~J2127.4+5654 & RS & $1.5\times10^{7}$ $^{\rm c}$ & \cite{Miniutti:2009swiftj2127} & $0.72^{+0.14}_{-0.20}$ & $^{\rm d}$ & \cite{Jiang:2019highdensity}\\
IRAS~09149--6206 & RS & $10^{8.0\pm0.6}$ & \cite{Walton:2020iras} & $0.94^{+0.02}_{-0.07}$ & 90\% & \cite{Walton:2020iras}\\
Q2237+305 & RS & $10^{9.08\pm0.39}$ $^{\rm e}$ & \cite{Reynolds:2014einsteincross} & $0.74^{+0.06}_{-0.03}$ & 90\% & \cite{Reynolds:2014einsteincross}\\
H1821+643 & RS & $(3.0\pm1.5)\times10^{9}$ & \cite{SiskReynes:2026demographics} & $0.62^{+0.22}_{-0.37}$ & 90\% & \cite{Sisk-Reynes:2022aib}\\
M87* & VLBI & $6.5\times10^{9}$ $^{\rm f}$ & \cite{EventHorizonTelescope:2019m87mass} & \multicolumn{2}{l}{$|a_\ast|\lesssim0.2$ disfavored $^{\rm g}$} & \cite{EventHorizonTelescope:2026cny}\\
\bottomrule
\end{tabular*}
\noindent{\footnotesize{Mass uncertainties are $1\sigma$ unless noted. $^{\rm a}$ 90\% credible interval for the source-frame remnant mass. The corresponding GW spin intervals are also 90\% credible. $^{\rm b}$ Statistical uncertainty only. $^{\rm c}$ Mass adopted in Ref.~\cite{Miniutti:2009swiftj2127}, which gives no uncertainty; the figure uses a nominal $\pm50\%$ bar, following Ref.~\cite{Reynolds:2020constraints}. $^{\rm d}$ Jiang et al.~\cite{Jiang:2019highdensity} give this interval in Appendix~A and Table~A2 without stating a confidence level, but the compilation of Reynolds~\cite{Reynolds:2020constraints} lists it as a 90\% range. $^{\rm e}$ H$\beta$ virial estimate as quoted by Reynolds et al.~\cite{Reynolds:2014einsteincross}; no confidence level is stated. $^{\rm f}$ $(6.5\pm0.2_{\rm stat}\pm0.7_{\rm sys})\times10^{9}\,M_\odot$. The figure adds the statistical and systematic uncertainties in quadrature. $^{\rm g}$ Described as marginally disfavored. Two-sample Kolmogorov--Smirnov tests for the adopted magnetically arrested disk model library give $p=0.026$ for $a_\ast=0$ and $p=0.049$ for $a_\ast=-0.25$; models with $a_\ast=+0.25$ remain plausible at $p\simeq0.14$. $^{\rm h}$ Steiner et al. report a most probable signed spin of $0.34$ and a 90\% interval from $-0.11$ to $0.71$. The figure shows the corresponding range of $|a_\ast|$, from $0$ to $0.71$. $^{\rm i}$ Draghis et al.~\cite{Draghis:2025cygx1} adopt $0.98\pm0.01$ to cover the statistical $1\sigma$ intervals from the two halves of the observation, $0.975^{+0.004}_{-0.005}$ and $0.981^{+0.004}_{-0.005}$; no confidence level is given for the combined range. $^{\rm j}$ From the X-ray variability break frequency; 90\% confidence, the convention used throughout Ref.~\cite{McHardy:2005mcg63015}. $^{\rm k}$ Reid et al.'s abstract gives the tabulated mass and uncertainties. Section~3.2 gives a minimum-width 68\% interval of $10.5$--$14.3\,M_\odot$. $^{\rm l}$ Lower boundary of the confidence interval for the lamppost fit. $^{\rm m}$ The continuum-fitting model assumes that the black hole spin is aligned with the binary orbital angular momentum and allows $a_\ast$ up to 0.9999 without imposing the thin-disk equilibrium bound from photon capture. $^{\rm n}$ This continuum-fitting limit includes estimated systematic uncertainties (Reid et al.~\cite{Reid:2014grs1915} describe the analysis as preliminary). Other published values for these sources, not plotted: Cyg~X-1, $0.97^{+0.014}_{-0.02}$ (90\%) from reflection~\cite{Fabian:2012ig}; GRS~1915+105, $a_\ast>0.98$ from continuum fitting with an earlier distance and mass~\cite{McClintock:2006grs1915}, and $0.98\pm0.01$ or $0.56\pm0.02$ ($1\sigma$) from broadband and soft-band reflection fits, respectively~\cite{Blum:2009grs1915}; MCG--6-30-15, $a_\ast=0.989^{+0.009}_{-0.002}$ at 90\% confidence~\cite{Brenneman:2006spin}, $0.91^{+0.06}_{-0.07}$ (90\%, statistical only)~\cite{Marinucci:2014mcg63015}, and $0.95\pm0.01$ (no confidence level stated) in the twice-broken power-law emissivity fit, which the data prefer~\cite{Wilkins:2026mcg6}; Swift~J2127.4+5654, $0.6\pm0.2$ (90\%)~\cite{Miniutti:2009swiftj2127}; Q2237+305, $a_\ast>0.92$ at 68\% confidence from microlensing~\cite{Dai:2019qsoMicrolensingSpin}. An independent mass estimate for IRAS~09149--6206 is given in Ref.~\cite{GRAVITY:2020iras09149mass}.}}
\end{table}

The interest in measuring spin is, in part, that it records how a black hole has grown. Sustained accretion with a stable angular momentum axis can spin a black hole up, whereas repeated accretion episodes with changing orientations can limit the accumulated angular momentum~\cite{Thorne:1974ve,KingPringleHofmann:2008}. Mergers combine the spin angular momenta of the progenitor black holes with that of the orbit, producing remnants whose spins depend on the mass ratio and on the spin alignment before merger~\cite{Berti:2008af}. Spin is therefore both a property of an individual object and a diagnostic of the population from which that object is drawn, for supermassive~\cite{SiskReynes:2026demographics} and stellar-mass~\cite{Biscoveanu:2026decade} black holes alike.

Spin also governs how a black hole couples to the gas and magnetic fields around it, beginning with the accretion disk. For a radiatively efficient thin disk, continuum-fitting and reflection models often identify the inner emitting edge with the ISCO. For prograde orbits, increasing spin moves the ISCO inward and increases the binding energy available for radiation~\cite{Bardeen:1972fi,Thorne:1974ve}.
This relation underlies the use of disk emission as a spin diagnostic~\cite{McClintock:2013cf,Reynolds:2013xray}. In magnetized accretion flows, spin enters models for the launching of relativistic outflows and for the conversion of rotational energy into electromagnetic power~\cite{Blandford:1977ds}. In binaries, the component spins affect the inspiral through spin--orbit and spin--spin couplings, can drive precession of the orbital plane, and help determine the final mass and spin after merger~\cite{Racine:2008precession,Tiwari:2018gw}.

Because spin affects a wide range of physical processes, no single observable can be used to determine spin across all systems. Instead, the measurement method must be tailored to each source class. X-ray spectral models constrain the geometry of the emitting gas near the ISCO. Gravitational waves currently best constrain combinations of the component spins and the spin of the remnant. Horizon-scale images and polarization constrain the structure of the emission and of the magnetic fields in the immediate vicinity of supermassive black holes. A meaningful comparison must therefore specify the source class, the spin quantity inferred, and the assumptions that connect the data to that quantity.

\section{Complementary Approaches to Measuring Black Hole Spin}

\subsection{X-Ray Spectral Probes of Accreting Black Holes}

Among electromagnetic techniques, the most mature spin constraints come from X-ray observations of accreting black holes~\cite{Reynolds:2020constraints}. In stellar-mass X-ray binaries, continuum fitting infers the inner disk radius from the thermal disk spectrum under the assumption of a radiatively efficient, geometrically thin disk extending to the ISCO. The observational logic of this approach was laid out nearly three decades ago and has been refined since~\cite{Zhang:1997obs,McClintock:2013cf}. Reflection spectroscopy uses a different observable: hard photons from a corona irradiate the disk and generate a reprocessed spectrum containing fluorescent lines (most prominently Fe~K$\alpha$), absorption edges, and a Compton hump. Relativistic Doppler shifts, gravitational redshift, and light bending reshape these features in a spin-dependent way, allowing the inner flow geometry and the spin to be inferred from broadband spectral modeling~\cite{Reynolds:2013xray,Reynolds:2020constraints}.

While these two methods can sometimes be applied to the same source, each one has its own domain. Continuum fitting is most powerful in thermally dominated states of stellar-mass systems with well-measured mass, distance, and inclination. Reflection spectroscopy does not require the black hole mass and can be applied to both X-ray binaries and active galactic nuclei (AGN), so it extends spin studies to supermassive black holes. X-ray reverberation uses energy-dependent time lags to constrain light-travel times and the geometry of the corona and inner disk~\cite{Uttley:2014reverb,Kara:2019reverb}. Models of low-frequency quasi-periodic oscillations (QPOs) provide another spin-sensitive diagnostic, conditional on the physical origin of the oscillations~\cite{Ingram:2020qpo}. Spin constraints depend on how well the analysis accounts for disk thickness, the location of the emitting inner edge, disk and corona physics, absorption, spectral complexity, and instrumental calibration~\cite{McClintock:2013cf,Reynolds:2013xray,Zdziarski:2025tension}.

Making reflection-based spins reliable, and interpreting them as a population, are the subjects of the two X-ray contributions to this Special Issue. Garc\'ia et al.~\cite{Garcia:2026quality} distill the discussions held at the 2025 Wake Forest workshop into a practical quality-control framework for reflection-based spin measurements. It rests on three pillars: \emph{detectability} (relativistic reflection is unambiguously present in the data), \emph{uniqueness} (it can be disentangled from competing spectral components and instrumental effects), and \emph{robustness} (the inferred spin is stable under reasonable variations of the analysis). From these, the authors derive explicit criteria, a tiered scheme for classifying published measurements, and a reporting checklist, as the foundation for a vetted, community-maintained catalog of reliable spins. Sisk-Reyn\'es et al.~\cite{SiskReynes:2026demographics} compile 51 reflection-based spin estimates for AGN, including 13 low-mass AGN, with ancillary redshifts, Eddington ratios, and X-ray luminosities. Of the 51 estimates, 22 have two-sided bounds and 29 have only lower limits. The sample hints at lower spins above $\sim10^{8}\,M_\odot$ and shows no obvious visual trend with Eddington ratio. Its heterogeneity and the large number of limits preclude a formal correlation analysis or a clear distinction between the proposed growth scenarios. The authors outline how a prospective NewAthena survey, analyzed with hierarchical Bayesian population inference, could improve these tests.

\subsection{Gravitational-Wave Probes of Spin and Binary Dynamics}

Gravitational-wave observations approach spin from a conceptually different direction. For compact binaries, spin is inferred purely from the conservative and dissipative dynamics of the two-body spacetime. The inspiral is driven by gravitational radiation reaction, as in the Peters--Mathews treatment~\cite{Peters:1963kepler,Peters:1964motion}, while modern spin inference relies on post-Newtonian, effective-one-body, numerical-relativity, and spin-precession formalisms~\cite{Blanchet:1996pn,Damour:2001eob,Racine:2008precession,Varma:2019nrsur7dq4}. The waveform encodes spin through its phase evolution and through the amplitude and phase modulations induced by precession. The most robustly measured spin combination is often the effective inspiral spin $\chi_{\rm eff}$, the mass-weighted average of the dimensionless component-spin projections along the orbital angular momentum. In-plane spins can drive precession and are commonly summarized by the effective precession parameter $\chi_{\rm p}$. This parameter is harder to recover, but it becomes accessible when precession is strong and the signal-to-noise ratio is sufficiently high~\cite{Tiwari:2018gw,LIGO:2021gwtc3,Hannam:2021gw200129}.

How much a signal reveals about spin depends on which part of the coalescence dominates it. In inspiral-dominated signal analyses, the component spins are measured mainly through secular phasing and precession-induced modulations, so the aligned combination $\chi_{\rm eff}$ is usually the best-constrained quantity, with weaker information on the individual spins and in-plane components~\cite{Plunkett:2026aiq}. At the other extreme, one may analyze only the late-time ringdown. If the post-merger remnant is well described by a perturbed Kerr black hole, then the quasinormal-mode frequencies and damping times are fixed by the remnant mass and spin~\cite{Berti:2009qnm}. The dominant mode can therefore yield a remnant-spin estimate, whereas a multimode ringdown opens the route to black hole spectroscopy~\cite{Carullo:2019spectroscopy,Giesler:2019overtones,Isi:2021ringdown}. In this Special Issue, Isi~\cite{Isi:2026ringdown} reviews the theory and practice of such measurements and compares the published ringdown spins of GW150914, GW190521, GW231123, and GW250114. For GW150914 and GW250114, the ringdown spins are broadly consistent with those inferred from the full signal, whereas for GW190521 and GW231123 the answer hinges on which modes are assumed to be present, with different identifications implying markedly different remnants. The ringdown therefore offers an independent test of full-signal spin inference, albeit one that is sensitive to the assumed mode content, to the chosen start time of the analysis, and to modeling choices.

In practice, many current analyses use the full inspiral--merger--ringdown signal. The data are compared either with semi-analytic waveform families calibrated to numerical relativity, such as modern effective-one-body and phenomenological models, or with numerical-relativity surrogate models where their parameter-space coverage allows~\cite{Ossokine:2020seobnr,Pratten:2021imrphenomxphm,Varma:2019nrsur,Varma:2019nrsur7dq4}. These full-signal fits tie together the component spins, merger dynamics, and remnant properties self-consistently, and they are often the most informative route when the full waveform is observed with a sufficient signal-to-noise ratio.

Because gravitational-wave detection does not require the black holes to emit light, it samples merging stellar-mass binaries, a population shaped more directly by stellar evolution, binary interaction, and dynamical assembly, rather than actively accreting systems. In this Special Issue, Biscoveanu~\cite{Biscoveanu:2026decade} reviews the first decade of these measurements, covering what the main formation pathways (isolated binaries, dynamical assembly in dense clusters, AGN disks, and hierarchical triples) predict for spin magnitudes and tilts, how well spins can be measured in single events, and what the population as a whole reveals. Population analyses through GWTC-5.0 favor predominantly non-extremal component spins and an effective-spin distribution that peaks near zero, with substantial support at negative $\chi_{\rm eff}$. GWTC-5.0 also supports a subpopulation with at least one rapidly spinning component. Inferred fractions depend on the population and selection models~\cite{LIGO:2021gwtc3,LIGO:2025gwtc4pop,LIGO:2026gwtc5pop,Biscoveanu:2026decade}. At the same time, individual events show that the catalog is not exhausted by the low-$\chi_{\rm eff}$ bulk. For example, GW190521 probed the high-mass merger regime~\cite{LIGO:2020gw190521}, GW231123 was reported with high component spins~\cite{LIGOScientific:2025gup}, and Hannam et al. reported strong-field precession in GW200129~\cite{Hannam:2021gw200129}, although the support for precession depends sensitively on how a coincident noise transient is modeled~\cite{Payne:2022gw200129,Biscoveanu:2026decade}.

\subsection{Horizon-Scale Images and Polarimetry}

Horizon-scale imaging and polarimetry provide the newest route toward black hole spin inference. Millimeter-wavelength very long baseline interferometry (VLBI) with the Event Horizon Telescope (EHT) resolves emission on scales of a few gravitational radii in the two black holes with the largest angular sizes on the sky, M87* and Sgr~A*, and its total-intensity and polarimetric images have made the near-horizon structure a direct observable~\cite{EHT:2019m87,EHT:2021pol,EHT:2022sgra,EHT:2024pol}. In this sense, horizon-scale work is part of a broader experimental program that includes precision stellar-orbit studies in the Galactic Center~\cite{Genzel:2024experimental}. Spin influences lensed photon trajectories, ring displacement and asymmetry, polarization patterns, and jet-launching conditions. However, these observables are degenerate with the properties of the radiating plasma, the magnetic-field topology, and the source variability, and their recovery is limited by sparse interferometric sampling~\cite{Gralla:2019rings,Tiede:2020tomography,Chael:2021innershadow}.

For this reason, the most robust current statements from horizon-scale observations remain conditional on the emission model. Imaging and polarimetry already discriminate among broad classes of accretion-flow and magnetic-field models, but direct spin constraints remain model dependent. Recent work has therefore focused on observables that can reduce the degeneracies between spacetime geometry and emission physics, including photon-ring and inner-shadow morphology~\cite{Gralla:2020shape,Chael:2021innershadow,Broderick:2022ringsize,Keeble:2025geom}, polarimetric symmetries and equatorial-disk models~\cite{Palumbo:2020symmetry,Palumbo:2024polarimetry}, and spin signatures in jet polarimetry and in spectra~\cite{Gelles:2025spinjet,Palumbo:2025spectra}. The recent EHT analysis of ring asymmetry in three epochs of M87* data, which marginally disfavors $|a_\ast|\lesssim0.2$, is an important example of a direct spin constraint, but it is explicitly conditional on the adopted class of general relativistic magnetohydrodynamic (GRMHD) models, namely magnetically arrested disks~\cite{EventHorizonTelescope:2026cny}.

Which image features carry spin information, and how strongly each depends on the emission model, is the subject of the two horizon-scale contributions to this Special Issue. Palumbo~\cite{Palumbo:2026intensity} reviews the spin signatures in time-averaged total-intensity images, dividing them into coarse features that ground-based VLBI at 230 and 345\,GHz can already reach (ring size and brightness asymmetry) and fine features of the strongly lensed photon ring that call for space baselines or substantially higher frequencies. What distinguishes the two classes is how strongly they depend on the poorly known accretion flow: the photon ring largely washes out those details, which leads Palumbo to anticipate spin measurements at the $\sim$10\% level for both M87* and Sgr~A* once strong-lensing features are resolved. Wong et al.~\cite{Wong:2026polarimetry} review the complementary polarimetric signatures, separating those imprinted by the propagation of light through the Kerr geometry from those that arise because spin shapes the horizon-threading electromagnetic fields and the dynamics of the magnetized plasma. They conclude that present EHT data constrain properties of the source (the geometry of the magnetic field, the magnetic flux state, the orientation, and the variability) much more robustly than the magnitude or sense of the spin, and they argue that future programs should combine diagnostics whose systematics differ and check that they point to the same spin.

Future arrays, including space-based VLBI missions such as the Black Hole Explorer (BHEX), are expected to provide measurements of the spins of M87* and Sgr~A*~\cite{Johnson:2024bhex,Lupsasca:2024xhq,Palumbo:2026intensity}. Additionally, the spin of Sgr~A* may be measurable by tracking the orbits of stars in the Galactic Center, if stars with sufficiently small pericenter distances are identified~\cite{Genzel:2024experimental}.

\section{Challenges and Systematics}

Taken at face value, the three channels do not yet suggest a single universal spin picture. Published X-ray measurements often report high spins, especially in X-ray binaries and in a substantial subset of AGN~\cite{Reynolds:2020constraints,Zdziarski:2025tension,SiskReynes:2026demographics}, whereas gravitational-wave catalogs favor effective spins clustered much closer to zero for most merging stellar-mass binaries~\cite{Roulet:2021chieff,LIGO:2021gwtc3,LIGO:2025gwtc4pop,LIGO:2026gwtc5pop,Biscoveanu:2026decade}. Horizon-scale imaging is only beginning to make spin-sensitive measurements for nearby supermassive black holes~\cite{EventHorizonTelescope:2026cny,Palumbo:2026intensity,Wong:2026polarimetry}. This juxtaposition is one of the key themes motivating this Special Issue.

This contrast arises in part from differences in what the methods can observe: each samples different sources and spin quantities and relies on a different set of assumptions. X-ray analyses usually target black holes whose accretion histories may themselves have altered the spin, and flux-limited samples overrepresent rapidly spinning, radiatively efficient sources~\cite{Reynolds:2020constraints,SiskReynes:2026demographics}. Gravitational-wave measurements often constrain projections of the spins more strongly than their full magnitudes and are sensitive only to systems that merge within the detector band. Horizon-scale imaging currently probes only two nearby supermassive black holes, in which emission physics, variability, and magnetic topology remain part of the inference problem. The contrast between the small spins inferred from gravitational waves and the large spins reported for X-ray binaries nevertheless remains unexplained, and resolving it will require an understanding of X-ray selection effects and measurement systematics comparable to that achieved for gravitational-wave catalogs~\cite{Biscoveanu:2026decade}; the quality criteria proposed by Garc\'ia et al.~\cite{Garcia:2026quality} are a step in this direction. A coherent astrophysical interpretation will therefore require population synthesis, forward modeling, and, wherever possible, cross-checks among independent observables on the same source class.

Each method also has systematic uncertainties of its own, because spin is never the only parameter that shapes the signal. In X-ray work, continuum fitting depends on the disk being thin enough for the relevant approximations to hold, on the inner edge coinciding with the ISCO, and on reliable dynamical inputs for mass, distance, and inclination~\cite{McClintock:2013cf}. Reflection spectroscopy depends on how the corona illuminates the disk and on how the disk atmosphere, ionization structure, absorption, calibration, and spectral complexity are handled in practice~\cite{Reynolds:2013xray,Reynolds:2020constraints,Garcia:2026quality}. Even when formal statistical uncertainties are small, these modeling choices can significantly shift the inferred spin~\cite{Zdziarski:2025tension,Garcia:2026quality}.

In gravitational-wave inference, the main difficulty is degeneracy among the source parameters: spin is partially degenerate with mass ratio, orbital orientation, and higher-order waveform structure, and precession is not easily recovered unless the geometry and signal strength are favorable~\cite{Tiwari:2018gw,Hannam:2021gw200129}. Population-level conclusions depend on prior choices, selection effects, and waveform systematics~\cite{LIGO:2021gwtc3,Perigois:2023gwtc3,Biscoveanu:2026decade}, and for short, merger-dominated signals from massive binaries, waveform-model differences and transient detector noise can significantly affect the inferred spins, which makes independent ringdown analyses a valuable cross-check~\cite{Biscoveanu:2026decade,Isi:2026ringdown}. Horizon-scale imaging adds another layer of difficulty, because the measured visibilities must be interpreted through time-variable plasma models, sparse baseline coverage, Faraday effects, and, for Sgr~A*, interstellar scattering and rapid variability~\cite{EHT:2019m87,Tiede:2020tomography,EHT:2021pol,EHT:2022sgra,EHT:2024pol,Wong:2026polarimetry}. A useful way to frame the problem is therefore not to ask which method is ``best'' but which set of assumptions is most appropriate for the source class under study.

\section{Conclusions}

Black hole spin has transitioned from a primarily theoretical parameter to a quantity that can be constrained from several largely independent directions. This is the central reason why it deserves a dedicated Special Issue. Spin links strong-gravity dynamics to astrophysical history: it informs how black holes grow, how efficiently they radiate, how they launch outflows, and how binaries inspiral and merge. However, the same diversity of physical roles makes the inference problem subtle, because each method entangles spin with a different set of modeling assumptions.

All three routes will gain from facilities that are now operating or planned. High-resolution XRISM spectra and proposed spectroscopy and timing studies with NewAthena will sharpen inferences about accretion geometry and spin~\cite{Garcia:2026quality,SiskReynes:2026demographics}. Larger gravitational-wave catalogs, improved waveform models, and next-generation observatories will refine spin demographics, expand coverage of intermediate-mass systems, and enable spin studies of massive black hole binaries~\cite{Punturo:2010zz,Reitze:2019iox,LISA:2017pwj,Biscoveanu:2026decade}. Higher-resolution VLBI, improved polarimetry, and photon-ring diagnostics will strengthen geometric spin constraints where the relevant structures are detected and modeled~\cite{Johnson:2024bhex,Palumbo:2026intensity,Wong:2026polarimetry}.

In this Editorial, we have only set the stage, emphasizing why spin matters, outlining the logic of the principal measurement strategies, and highlighting the emerging but still incomplete observational picture of spinning black holes. The six contributions to this Special Issue~\cite{SiskReynes:2026demographics,Garcia:2026quality,Biscoveanu:2026decade,Isi:2026ringdown,Palumbo:2026intensity,Wong:2026polarimetry} develop these themes in depth. The most significant advances will come from integrating the different ways of inferring black hole spin rather than ranking them. X-ray observations are the most direct probe of spin in radiatively efficient accretors, gravitational waves reveal the spin configurations of merging binaries, and horizon-scale images trace the geometry near the horizons of nearby supermassive black holes. Together, these approaches link black hole spin across mass scales, environments, and epochs. For now, the only firm conclusion is the need for a complementary view of black hole spin. With such a view, spin will become a precision probe of both astrophysics and fundamental physics in the coming years.

\vspace{6pt} 

\authorcontributions{This Editorial was prepared as the introduction to a Special Issue. All authors contributed to the conception, drafting, and revision of the manuscript and approved the final version.}

\funding{D.E.A.G.~was supported by the Gordon and Betty Moore Foundation (Grant \#12987) and by the Black Hole Initiative through the Gordon and Betty Moore Foundation (Grant \#13526) and the John Templeton Foundation (Grant \#63445). G.N.W.~was supported by the Taplin Fellowship and the Leinweber Forum for Theoretical Physics.}

\institutionalreview{Not applicable.}

\informedconsent{Not applicable.}

\dataavailability{No new data were created or analyzed in this study.} 

\acknowledgments{The authors express their gratitude to the contributors to this Special Issue. We thank the Physics Department and the Office of Global Affairs at Wake Forest University for funding the workshop ``Taking Spin Measurements for a Spin: Recent Progress on Black Hole Spin Measurements Across the Electromagnetic and Gravitational Spectra,'' held at Wake Forest University on 25--26 September 2025. This workshop aimed to provide a platform for the X-ray, gravitational-wave, and horizon-scale imaging communities to engage in meaningful interactions and exchange ideas. Anthropic's Claude (Fable 5.2) assisted with proofreading.}

\conflictsofinterest{The authors declare no conflicts of interest.} 

\isPreprints{}{
\begin{adjustwidth}{-\extralength}{0cm}
} 
\reftitle{References}
\bibliography{spin}

@article{Reynolds:2020constraints,
    author = "Reynolds, Christopher S.",
    title = "{Observational Constraints on Black Hole Spin}",
    eprint = "2011.08948",
    archivePrefix = "arXiv",
    journal = "{Ann. Rev. Astron. Astrophys.}",
    volume = "59",
    pages = "117--154",
    year = "2021",
    doi = "10.1146/annurev-astro-112420-035022"
}

@article{Kerr:1963metric,
    author = "Kerr, Roy P.",
    title = "{Gravitational Field of a Spinning Mass as an Example of Algebraically Special Metrics}",
    journal = "{Phys. Rev. Lett.}",
    volume = "11",
    pages = "237--238",
    year = "1963",
    doi = "10.1103/PhysRevLett.11.237"
}

@article{Carter:1971degrees,
    author = "Carter, Brandon",
    title = "{Axisymmetric Black Hole Has Only Two Degrees of Freedom}",
    journal = "{Phys. Rev. Lett.}",
    volume = "26",
    pages = "331--333",
    year = "1971",
    doi = "10.1103/PhysRevLett.26.331"
}

@article{Robinson:1975uniqueness,
    author = "Robinson, D. C.",
    title = "{Uniqueness of the Kerr Black Hole}",
    journal = "{Phys. Rev. Lett.}",
    volume = "34",
    pages = "905--906",
    year = "1975",
    doi = "10.1103/PhysRevLett.34.905"
}

@article{Bardeen:1972fi,
    author = "Bardeen, James M. and Press, William H. and Teukolsky, Saul A.",
    title = "{Rotating Black Holes: Locally Nonrotating Frames, Energy Extraction, and Scalar Synchrotron Radiation}",
    journal = "{Astrophys. J.}",
    volume = "178",
    pages = "347--370",
    year = "1972",
    doi = "10.1086/151796"
}

@article{McClintock:2013cf,
    author = "McClintock, Jeffrey E. and Narayan, Ramesh and Steiner, James F.",
    title = "{Black Hole Spin via Continuum Fitting and the Role of Spin in Powering Transient Jets}",
    eprint = "1303.1583",
    archivePrefix = "arXiv",
    journal = "{Space Sci. Rev.}",
    volume = "183",
    pages = "295--322",
    year = "2014",
    doi = "10.1007/s11214-013-0003-9"
}

@article{Reynolds:2013xray,
    author = "Reynolds, Christopher S.",
    title = "{Measuring Black Hole Spin using X-ray Reflection Spectroscopy}",
    eprint = "1302.3260",
    archivePrefix = "arXiv",
    journal = "{Space Sci. Rev.}",
    volume = "183",
    pages = "277--294",
    year = "2014",
    doi = "10.1007/s11214-013-0006-6"
}

@article{Tiwari:2018gw,
    author = "Tiwari, Vaibhav and Fairhurst, Stephen and Hannam, Mark",
    title = "{Constraining Black-hole Spins with Gravitational-wave Observations}",
    eprint = "1809.01401",
    archivePrefix = "arXiv",
    primaryClass = "gr-qc",
    doi = "10.3847/1538-4357/aae8df",
    journal = "Astrophys. J.",
    volume = "868",
    pages = "140",
    year = "2018"
}

@article{LIGO:2021gwtc3,
    author = "{LIGO Scientific Collaboration} and {Virgo Collaboration} and {KAGRA Collaboration}",
    title = "{Population of Merging Compact Binaries Inferred Using Gravitational Waves through GWTC-3}",
    eprint = "2111.03634",
    archivePrefix = "arXiv",
    primaryClass = "astro-ph.HE",
    doi = "10.1103/PhysRevX.13.011048",
    journal = "Phys. Rev. X",
    volume = "13",
    pages = "011048",
    year = "2023"
}

@article{EHT:2019m87,
    author = "{Event Horizon Telescope Collaboration}",
    title = "{First M87 Event Horizon Telescope Results. I. The Shadow of the Supermassive Black Hole}",
    eprint = "1906.11238",
    archivePrefix = "arXiv",
    journal = "{Astrophys. J. Lett.}",
    volume = "875",
    pages = "L1",
    year = "2019",
    doi = "10.3847/2041-8213/ab0ec7"
}

@article{EHT:2021pol,
    author = "{Event Horizon Telescope Collaboration}",
    title = "{First M87 Event Horizon Telescope Results. VII. Polarization of the Ring}",
    eprint = "2105.01169",
    archivePrefix = "arXiv",
    journal = "{Astrophys. J. Lett.}",
    volume = "910",
    pages = "L12",
    year = "2021",
    doi = "10.3847/2041-8213/abe71d"
}

@article{EHT:2024pol,
    author = "{Event Horizon Telescope Collaboration}",
    title = "{First Sagittarius A* Event Horizon Telescope Results. VII. Polarization of the Ring}",
    journal = "{Astrophys. J. Lett.}",
    volume = "964",
    pages = "L25",
    year = "2024",
    doi = "10.3847/2041-8213/ad2df0"
}

@article{LIGOScientific:2020ibl,
    author = "{LIGO Scientific Collaboration} and {Virgo Collaboration}",
    title = "{GWTC-2: Compact Binary Coalescences Observed by LIGO and Virgo During the First Half of the Third Observing Run}",
    eprint = "2010.14527",
    archivePrefix = "arXiv",
    primaryClass = "gr-qc",
    doi = "10.1103/PhysRevX.11.021053",
    journal = "Phys. Rev. X",
    volume = "11",
    pages = "021053",
    year = "2021"
}

@article{LIGOScientific:2025gup,
    author = "{LIGO Scientific Collaboration} and {Virgo Collaboration} and {KAGRA Collaboration}",
    title = "{GW231123: A Binary Black Hole Merger with Total Mass 190--265 $M_{\odot}$}",
    eprint = "2507.08219",
    archivePrefix = "arXiv",
    primaryClass = "astro-ph.HE",
    doi = "10.3847/2041-8213/ae0c9c",
    journal = "Astrophys. J. Lett.",
    volume = "993",
    pages = "L25",
    year = "2025"
}

@article{Orosz:2011j1550,
    author = "Orosz, Jerome A. and Steiner, James F. and McClintock, Jeffrey E. and Torres, Manuel A. P. and Remillard, Ronald A. and Bailyn, Charles D. and Miller, Jon M.",
    title = "{An Improved Dynamical Model for the Microquasar XTE J1550--564}",
    eprint = "1101.2499",
    archivePrefix = "arXiv",
    primaryClass = "astro-ph.HE",
    doi = "10.1088/0004-637X/730/2/75",
    journal = "Astrophys. J.",
    volume = "730",
    pages = "75",
    year = "2011"
}

@article{Steiner:2011j1550,
    author = "Steiner, James F. and Reis, Rubens C. and McClintock, Jeffrey E. and Narayan, Ramesh and Remillard, Ronald A. and Orosz, Jerome A. and Gou, Lijun and Fabian, Andrew C. and Torres, Manuel A. P.",
    title = "{The Spin of the Black Hole Microquasar XTE J1550--564 via the Continuum-Fitting and Fe-Line Methods}",
    eprint = "1010.1013",
    archivePrefix = "arXiv",
    primaryClass = "astro-ph.HE",
    doi = "10.1111/j.1365-2966.2011.19089.x",
    journal = "Mon. Not. Roy. Astron. Soc.",
    volume = "416",
    pages = "941--958",
    year = "2011"
}

@article{Miller-Jones:2021gwm,
    author = "Miller-Jones, James C. A. and others",
    title = "{Cygnus X-1 contains a 21-solar-mass black hole--Implications for massive star winds}",
    eprint = "2102.09091",
    archivePrefix = "arXiv",
    primaryClass = "astro-ph.HE",
    doi = "10.1126/science.abb3363",
    journal = "Science",
    volume = "371",
    number = "6533",
    pages = "1046--1049",
    year = "2021"
}

@article{Zhao:2021vbn,
    author = "Zhao, Xueshan and Gou, Lijun and Dong, Yanting and Zheng, Xueying and Steiner, James F. and Miller-Jones, James C. A. and Bahramian, Arash and Orosz, Jerome A. and Feng, Ye",
    title = "{Re-estimating the Spin Parameter of the Black Hole in Cygnus X-1}",
    eprint = "2102.09093",
    archivePrefix = "arXiv",
    primaryClass = "astro-ph.HE",
    doi = "10.3847/1538-4357/abbcd6",
    journal = "Astrophys. J.",
    volume = "908",
    number = "2",
    pages = "117",
    year = "2021"
}

@article{Fabian:2012ig,
    author = "Fabian, A. C. and Wilkins, D. R. and Miller, J. M. and Reis, R. C. and Reynolds, C. S. and Cackett, E. M. and Nowak, M. A. and Pooley, G. G. and Pottschmidt, K. and Sanders, J. S. and Ross, R. R. and Wilms, J.",
    title = "{On the determination of the spin of the black hole in Cyg X-1 from X-ray reflection spectra}",
    eprint = "1204.5854",
    archivePrefix = "arXiv",
    primaryClass = "astro-ph.HE",
    doi = "10.1111/j.1365-2966.2012.21185.x",
    journal = "Mon. Not. Roy. Astron. Soc.",
    volume = "424",
    pages = "217--223",
    year = "2012"
}

@article{Reid:2014grs1915,
    author = "Reid, M. J. and McClintock, J. E. and Steiner, J. F. and Steeghs, D. and Remillard, R. A. and Dhawan, V. and Narayan, R.",
    title = "{A Parallax Distance to the Microquasar GRS 1915+105 and a Revised Estimate of its Black Hole Mass}",
    eprint = "1409.2453",
    archivePrefix = "arXiv",
    primaryClass = "astro-ph.GA",
    doi = "10.1088/0004-637X/796/1/2",
    journal = "Astrophys. J.",
    volume = "796",
    pages = "2",
    year = "2014"
}

@article{McClintock:2006grs1915,
    author = "McClintock, Jeffrey E. and Shafee, Rebecca and Narayan, Ramesh and Remillard, Ronald A. and Davis, Shane W. and Li, Li-Xin",
    title = "{The Spin of the Near-Extreme Kerr Black Hole GRS 1915+105}",
    eprint = "astro-ph/0606076",
    archivePrefix = "arXiv",
    doi = "10.1086/508457",
    journal = "Astrophys. J.",
    volume = "652",
    pages = "518--539",
    year = "2006"
}

@article{Blum:2009grs1915,
    author = "Blum, J. L. and Miller, J. M. and Fabian, A. C. and Miller, M. C. and Homan, J. and van der Klis, M. and Cackett, E. M. and Reis, R. C.",
    title = "{Measuring the Spin of GRS 1915+105 with Relativistic Disk Reflection}",
    eprint = "0909.5383",
    archivePrefix = "arXiv",
    primaryClass = "astro-ph.HE",
    doi = "10.1088/0004-637X/706/1/60",
    journal = "Astrophys. J.",
    volume = "706",
    pages = "60--66",
    year = "2009"
}

@article{Miller:2013grs1915,
    author = "Miller, J. M. and others",
    title = "{NuSTAR Spectroscopy of GRS 1915+105: Disk Reflection, Spin, and Connections to Jets}",
    eprint = "1308.4669",
    archivePrefix = "arXiv",
    primaryClass = "astro-ph.HE",
    doi = "10.1088/2041-8205/775/2/L45",
    journal = "Astrophys. J. Lett.",
    volume = "775",
    pages = "L45",
    year = "2013"
}

@article{McHardy:2005mcg63015,
    author = "McHardy, I. M. and Gunn, K. F. and Uttley, P. and Goad, M. R.",
    title = "{MCG--6-30-15: Long Time-scale X-ray Variability, Black Hole Mass and AGN High States}",
    eprint = "astro-ph/0503100",
    archivePrefix = "arXiv",
    doi = "10.1111/j.1365-2966.2005.08992.x",
    journal = "Mon. Not. Roy. Astron. Soc.",
    volume = "359",
    pages = "1469--1480",
    year = "2005"
}

@article{Brenneman:2006spin,
    author = "Brenneman, Laura W. and Reynolds, Christopher S.",
    title = "{Constraining Black Hole Spin via X-Ray Spectroscopy}",
    eprint = "astro-ph/0608502",
    archivePrefix = "arXiv",
    journal = "{Astrophys. J.}",
    volume = "652",
    pages = "1028--1043",
    year = "2006",
    doi = "10.1086/508146"
}

@article{Miniutti:2009swiftj2127,
    author = "Miniutti, G. and Panessa, F. and De Rosa, A. and Fabian, A. C. and Malizia, A. and Molina, M. and Miller, J. M. and Vaughan, S.",
    title = "{An Intermediate Black Hole Spin in the NLS1 Galaxy SWIFT J2127.4+5654: Chaotic Accretion or Spin Energy Extraction?}",
    eprint = "0905.2891",
    archivePrefix = "arXiv",
    primaryClass = "astro-ph.HE",
    doi = "10.1111/j.1365-2966.2009.15092.x",
    journal = "Mon. Not. Roy. Astron. Soc.",
    volume = "398",
    pages = "255--262",
    year = "2009"
}

@article{Walton:2020iras,
    author = "Walton, D. J. and Alston, W. N. and Kosec, P. and Fabian, A. C. and Gallo, L. C. and Garcia, J. A. and Miller, J. M. and Nardini, E. and Reynolds, M. T. and Ricci, C. and Stern, D. and Dauser, T. and Harrison, F. A. and Reynolds, C. S.",
    title = "{A Full Characterization of the Supermassive Black Hole in IRAS 09149--6206}",
    eprint = "2009.10734",
    archivePrefix = "arXiv",
    primaryClass = "astro-ph.HE",
    journal = "{Mon. Not. Roy. Astron. Soc.}",
    volume = "499",
    number = "1",
    pages = "1480--1498",
    year = "2020",
    doi = "10.1093/mnras/staa2961"
}

@article{GRAVITY:2020iras09149mass,
    author = "{GRAVITY Collaboration}",
    title = "{The Spatially Resolved Broad Line Region of IRAS 09149--6206}",
    eprint = "2009.08463",
    archivePrefix = "arXiv",
    primaryClass = "astro-ph.GA",
    doi = "10.1051/0004-6361/202039067",
    journal = "Astron. Astrophys.",
    volume = "643",
    pages = "A154",
    year = "2020"
}

@article{Dai:2019qsoMicrolensingSpin,
    author = "Dai, Xinyu and Steele, Shaun and Guerras, Eduardo and Morgan, Christopher W. and Chen, Bin",
    title = "{Constraining Quasar Relativistic Reflection Regions and Spins with Microlensing}",
    eprint = "1901.06007",
    archivePrefix = "arXiv",
    primaryClass = "astro-ph.HE",
    doi = "10.3847/1538-4357/ab1d56",
    journal = "Astrophys. J.",
    volume = "879",
    pages = "35",
    year = "2019"
}

@article{Sisk-Reynes:2022aib,
    author = "Sisk-Reyn{\'e}s, J{\'u}lia and Reynolds, Christopher S. and Matthews, James H. and Smith, Robyn N.",
    title = "{Evidence for a moderate spin from X-ray reflection of the high-mass supermassive black hole in the cluster-hosted quasar H1821+643}",
    eprint = "2205.12974",
    archivePrefix = "arXiv",
    primaryClass = "astro-ph.HE",
    doi = "10.1093/mnras/stac1389",
    journal = "Mon. Not. Roy. Astron. Soc.",
    volume = "514",
    pages = "2568--2580",
    year = "2022"
}

@article{EventHorizonTelescope:2019m87mass,
    author = "{Event Horizon Telescope Collaboration}",
    title = "{First M87 Event Horizon Telescope Results. VI. The Shadow and Mass of the Central Black Hole}",
    eprint = "1906.11243",
    archivePrefix = "arXiv",
    primaryClass = "astro-ph.GA",
    doi = "10.3847/2041-8213/ab1141",
    journal = "Astrophys. J. Lett.",
    volume = "875",
    pages = "L6",
    year = "2019"
}

@article{GRAVITY:2021xju,
    author = "{GRAVITY Collaboration}",
    title = "{Mass distribution in the Galactic Center based on interferometric astrometry of multiple stellar orbits}",
    eprint = "2112.07478",
    archivePrefix = "arXiv",
    primaryClass = "astro-ph.GA",
    doi = "10.1051/0004-6361/202142465",
    journal = "Astron. Astrophys.",
    volume = "657",
    pages = "L12",
    year = "2022"
}

@article{EventHorizonTelescope:2026cny,
    author = "Bernshteyn, Vadim and Conroy, Nicholas S. and Baub{\"o}ck, Michi and Tiede, Paul and Joshi, Abhishek V. and Prather, Ben S. and Gammie, Charles F. and {Event Horizon Telescope Collaboration}",
    title = "{Ring Asymmetry and Spin in M87*}",
    eprint = "2601.00394",
    archivePrefix = "arXiv",
    primaryClass = "astro-ph.HE",
    doi = "10.3847/1538-4357/ae34af",
    journal = "Astrophys. J.",
    volume = "1000",
    pages = "231",
    year = "2026"
}

@article{Punturo:2010zz,
    author = "Punturo, M. and others",
    title = "{The Einstein Telescope: a third-generation gravitational wave observatory}",
    doi = "10.1088/0264-9381/27/19/194002",
    journal = "Class. Quant. Grav.",
    volume = "27",
    pages = "194002",
    year = "2010"
}

@article{Reitze:2019iox,
    author = "Reitze, David and others",
    title = "{Cosmic Explorer: The U.S. Contribution to Gravitational-Wave Astronomy beyond LIGO}",
    eprint = "1907.04833",
    archivePrefix = "arXiv",
    primaryClass = "astro-ph.IM",
    journal = "Bull. Am. Astron. Soc.",
    volume = "51",
    number = "7",
    pages = "035",
    year = "2019"
}

@article{Kawamura:2020pcg,
    author = "Kawamura, Seiji and others",
    title = "{Current status of space gravitational wave antenna DECIGO and B-DECIGO}",
    eprint = "2006.13545",
    archivePrefix = "arXiv",
    primaryClass = "gr-qc",
    doi = "10.1093/ptep/ptaa120",
    journal = "PTEP",
    volume = "2021",
    number = "5",
    pages = "05A105",
    year = "2021"
}

@article{Jani:2025lila,
    author = "Jani, Karan and others",
    title = "{Laser Interferometer Lunar Antenna (LILA): Advancing the U.S. Priorities in Gravitational-Wave and Lunar Science}",
    eprint = "2508.11631",
    archivePrefix = "arXiv",
    primaryClass = "gr-qc",
    journal = "{arXiv e-prints}",
    year = "2025"
}

@article{LISA:2017pwj,
    author = "Amaro-Seoane, Pau and others",
    title = "{Laser Interferometer Space Antenna}",
    eprint = "1702.00786",
    archivePrefix = "arXiv",
    primaryClass = "astro-ph.IM",
    journal = "{arXiv e-prints}",
    year = "2017"
}

@article{Mei:2020lrl,
    author = "Mei, Jianwei and others",
    title = "{The TianQin project: current progress on science and technology}",
    eprint = "2008.10332",
    archivePrefix = "arXiv",
    primaryClass = "gr-qc",
    doi = "10.1093/ptep/ptaa114",
    journal = "PTEP",
    volume = "2021",
    number = "5",
    pages = "05A107",
    year = "2021"
}

@article{Hu:2017mde,
    author = "Hu, Wen-Rui and Wu, Yue-Liang",
    title = "{The Taiji Program in Space for gravitational wave physics and the nature of gravity}",
    doi = "10.1093/nsr/nwx116",
    journal = "Natl. Sci. Rev.",
    volume = "4",
    number = "5",
    pages = "685--686",
    year = "2017"
}

@inproceedings{Johnson:2024bhex,
    author = "Johnson, Michael D. and others",
    title = "{The Black Hole Explorer: Motivation and Vision}",
    eprint = "2406.12917",
    archivePrefix = "arXiv",
    primaryClass = "astro-ph.IM",
    doi = "10.1117/12.3019835",
    booktitle = "{Space Telescopes and Instrumentation 2024: Optical, Infrared, and Millimeter Wave}",
    series = "Proc. SPIE Int. Soc. Opt. Eng.",
    volume = "13092",
    pages = "130922D",
    year = "2024"
}

@article{Thorne:1974ve,
    author = "Thorne, Kip S.",
    title = "{Disk-Accretion onto a Black Hole. II. Evolution of the Hole}",
    journal = "{Astrophys. J.}",
    volume = "191",
    pages = "507--520",
    year = "1974",
    doi = "10.1086/152991"
}

@article{KingPringleHofmann:2008,
    author = "King, A. R. and Pringle, J. E. and Hofmann, J. A.",
    title = "{The Evolution of Black Hole Mass and Spin in Active Galactic Nuclei}",
    eprint = "0801.1564",
    archivePrefix = "arXiv",
    primaryClass = "astro-ph",
    doi = "10.1111/j.1365-2966.2008.12943.x",
    journal = "Mon. Not. Roy. Astron. Soc.",
    volume = "385",
    pages = "1621--1627",
    year = "2008"
}

@article{Berti:2008af,
    author = "Berti, Emanuele and Volonteri, Marta",
    title = "{Cosmological Black Hole Spin Evolution by Mergers and Accretion}",
    eprint = "0802.0025",
    archivePrefix = "arXiv",
    primaryClass = "astro-ph",
    journal = "{Astrophys. J.}",
    volume = "684",
    pages = "822--828",
    year = "2008",
    doi = "10.1086/590379"
}

@article{Blandford:1977ds,
    author = "Blandford, R. D. and Znajek, R. L.",
    title = "{Electromagnetic Extraction of Energy from Kerr Black Holes}",
    journal = "{Mon. Not. Roy. Astron. Soc.}",
    volume = "179",
    pages = "433--456",
    year = "1977",
    doi = "10.1093/mnras/179.3.433"
}

@article{Racine:2008precession,
    author = "Racine, {\'E}ric",
    title = "{Analysis of Spin Precession in Binary Black Hole Systems Including Quadrupole-Monopole Interaction}",
    eprint = "0803.1820",
    archivePrefix = "arXiv",
    journal = "{Phys. Rev. D}",
    volume = "78",
    pages = "044021",
    year = "2008",
    doi = "10.1103/PhysRevD.78.044021"
}

@article{Zhang:1997obs,
    author = "Zhang, S. N. and Cui, Wei and Chen, Wen",
    title = "{Black Hole Spin in X-Ray Binaries: Observational Consequences}",
    journal = "{Astrophys. J. Lett.}",
    volume = "482",
    pages = "L155--L158",
    year = "1997",
    doi = "10.1086/310705"
}

@article{Uttley:2014reverb,
    author = "Uttley, P. and Cackett, Edward M. and Fabian, Andrew C. and Kara, Eda and Wilkins, Daniel R.",
    title = "{X-ray Reverberation around Accreting Black Holes}",
    eprint = "1405.6575",
    archivePrefix = "arXiv",
    journal = "{Astron. Astrophys. Rev.}",
    volume = "22",
    pages = "72",
    year = "2014",
    doi = "10.1007/s00159-014-0072-0"
}

@article{Kara:2019reverb,
    author = "Kara, E. and others",
    title = "{The Corona Contracts in a Black-hole Transient}",
    journal = "{Nature}",
    volume = "565",
    pages = "198--201",
    year = "2019",
    doi = "10.1038/s41586-018-0803-x"
}

@article{Ingram:2020qpo,
    author = "Ingram, Adam R. and Motta, Sara E.",
    title = "{A Review of Quasi-periodic Oscillations from Black Hole X-ray Binaries: Observation and Theory}",
    eprint = "2001.08758",
    archivePrefix = "arXiv",
    primaryClass = "astro-ph.HE",
    journal = "{New Astron. Rev.}",
    volume = "85",
    pages = "101524",
    year = "2019",
    doi = "10.1016/j.newar.2020.101524"
}

@article{Zdziarski:2025tension,
    author = "Zdziarski, Andrzej A. and Marcel, Gr{\'e}goire and Veledina, Alexandra and Olejak, Aleksandra and Lan{\v{c}}ov{\'a}, Debora",
    title = "{Spins of Black Holes in X-ray Binaries and the Tension with the Gravitational Wave Measurements}",
    eprint = "2506.00623",
    archivePrefix = "arXiv",
    primaryClass = "astro-ph.HE",
    journal = "{New Astron. Rev.}",
    volume = "102",
    pages = "101746",
    year = "2026",
    doi = "10.1016/j.newar.2025.101746"
}

@article{Peters:1963kepler,
    author = "Peters, P. C. and Mathews, J.",
    title = "{Gravitational Radiation from Point Masses in a Keplerian Orbit}",
    journal = "{Phys. Rev.}",
    volume = "131",
    pages = "435--440",
    year = "1963",
    doi = "10.1103/PhysRev.131.435"
}

@article{Peters:1964motion,
    author = "Peters, P. C.",
    title = "{Gravitational Radiation and the Motion of Two Point Masses}",
    journal = "{Phys. Rev.}",
    volume = "136",
    pages = "B1224--B1232",
    year = "1964",
    doi = "10.1103/PhysRev.136.B1224"
}

@article{Blanchet:1996pn,
    author = "Blanchet, Luc and Iyer, Bala R. and Will, Clifford M. and Wiseman, Alan G.",
    title = "{Gravitational-wave Forms from Inspiralling Compact Binaries to Second-post-Newtonian Order}",
    eprint = "gr-qc/9602024",
    archivePrefix = "arXiv",
    journal = "{Class. Quant. Grav.}",
    volume = "13",
    pages = "575--584",
    year = "1996",
    doi = "10.1088/0264-9381/13/4/002"
}

@article{Damour:2001eob,
    author = "Damour, Thibault",
    title = "{Coalescence of Two Spinning Black Holes: An Effective One-Body Approach}",
    eprint = "gr-qc/0103018",
    archivePrefix = "arXiv",
    journal = "{Phys. Rev. D}",
    volume = "64",
    pages = "124013",
    year = "2001",
    doi = "10.1103/PhysRevD.64.124013"
}

@article{Hannam:2021gw200129,
    author = "Hannam, Mark and others",
    title = "{General-relativistic Precession in a Black-hole Binary}",
    eprint = "2112.11300",
    archivePrefix = "arXiv",
    primaryClass = "gr-qc",
    doi = "10.1038/s41586-022-05212-z",
    journal = "Nature",
    volume = "610",
    pages = "652--655",
    year = "2022"
}

@article{Berti:2009qnm,
    author = "Berti, Emanuele and Cardoso, Vitor and Starinets, Andrei O.",
    title = "{Quasinormal Modes of Black Holes and Black Branes}",
    eprint = "0905.2975",
    archivePrefix = "arXiv",
    journal = "{Class. Quant. Grav.}",
    volume = "26",
    pages = "163001",
    year = "2009",
    doi = "10.1088/0264-9381/26/16/163001"
}

@article{Carullo:2019spectroscopy,
    author = "Carullo, Gregorio and Del Pozzo, Walter and Veitch, John",
    title = "{Observational Black Hole Spectroscopy: A Time-Domain Multimode Analysis of GW150914}",
    eprint = "1902.07527",
    archivePrefix = "arXiv",
    journal = "{Phys. Rev. D}",
    volume = "99",
    pages = "123029",
    year = "2019",
    doi = "10.1103/PhysRevD.99.123029"
}

@article{Giesler:2019overtones,
    author = "Giesler, Matthew and Isi, Maximiliano and Scheel, Mark A. and Teukolsky, Saul A.",
    title = "{Black Hole Ringdown: The Importance of Overtones}",
    eprint = "1903.08284",
    archivePrefix = "arXiv",
    journal = "{Phys. Rev. X}",
    volume = "9",
    pages = "041060",
    year = "2019",
    doi = "10.1103/PhysRevX.9.041060"
}

@article{Isi:2021ringdown,
    author = "Isi, Maximiliano and Farr, Will M.",
    title = "{Analyzing Black-Hole Ringdowns}",
    eprint = "2107.05609",
    archivePrefix = "arXiv",
    journal = "{arXiv e-prints}",
    year = "2021"
}

@article{Ossokine:2020seobnr,
    author = "Ossokine, Serguei and others",
    title = "{Multipolar Effective-One-Body Waveforms for Precessing Binary Black Holes: Construction and Validation}",
    eprint = "2004.09442",
    archivePrefix = "arXiv",
    journal = "{Phys. Rev. D}",
    volume = "102",
    pages = "044055",
    year = "2020",
    doi = "10.1103/PhysRevD.102.044055"
}

@article{Pratten:2021imrphenomxphm,
    author = "Pratten, Geraint and others",
    title = "{Computationally Efficient Models for the Dominant and Subdominant Harmonic Modes of Precessing Binary Black Holes}",
    eprint = "2004.06503",
    archivePrefix = "arXiv",
    primaryClass = "gr-qc",
    journal = "{Phys. Rev. D}",
    volume = "103",
    pages = "104056",
    year = "2021",
    doi = "10.1103/PhysRevD.103.104056"
}

@article{Varma:2019nrsur,
    author = "Varma, Vijay and Field, Scott E. and Scheel, Mark A. and Blackman, Jonathan and Kidder, Lawrence E. and Pfeiffer, Harald P.",
    title = "{Surrogate Model of Hybridized Numerical Relativity Binary Black Hole Waveforms}",
    eprint = "1812.07865",
    archivePrefix = "arXiv",
    journal = "{Phys. Rev. D}",
    volume = "99",
    pages = "064045",
    year = "2019",
    doi = "10.1103/PhysRevD.99.064045"
}

@article{Roulet:2021chieff,
    author = "Roulet, Javier and Chia, Horng Sheng and Olsen, Seth and Dai, Liang and Venumadhav, Tejaswi and Zackay, Barak and Zaldarriaga, Matias",
    title = "{Distribution of Effective Spins and Masses of Binary Black Holes from the LIGO and Virgo O1--O3a Observing Runs}",
    eprint = "2105.10580",
    archivePrefix = "arXiv",
    primaryClass = "astro-ph.HE",
    doi = "10.1103/PhysRevD.104.083010",
    journal = "Phys. Rev. D",
    volume = "104",
    pages = "083010",
    year = "2021"
}

@article{Perigois:2023gwtc3,
    author = "P{\'e}rigois, Carole and Mapelli, Michela and Santoliquido, Filippo and Bouffanais, Yann and Rufolo, Roberta",
    title = "{Binary Black Hole Spins: Model Selection with GWTC-3}",
    eprint = "2301.01312",
    archivePrefix = "arXiv",
    primaryClass = "astro-ph.HE",
    doi = "10.3390/universe9120507",
    journal = "Universe",
    volume = "9",
    pages = "507",
    year = "2023"
}

@article{LIGO:2020gw190521,
    author = "{LIGO Scientific Collaboration} and {Virgo Collaboration}",
    title = "{GW190521: A Binary Black Hole Merger with a Total Mass of 150 $M_{\odot}$}",
    eprint = "2009.01075",
    archivePrefix = "arXiv",
    primaryClass = "gr-qc",
    doi = "10.1103/PhysRevLett.125.101102",
    journal = "Phys. Rev. Lett.",
    volume = "125",
    pages = "101102",
    year = "2020"
}

@article{Genzel:2024experimental,
    author = "Genzel, Reinhard and Eisenhauer, Frank and Gillessen, Stefan",
    title = "{Experimental Studies of Black Holes: Status and Future Prospects}",
    eprint = "2404.03522",
    archivePrefix = "arXiv",
    primaryClass = "astro-ph.GA",
    doi = "10.1007/s00159-024-00154-z",
    journal = "Astron. Astrophys. Rev.",
    volume = "32",
    pages = "3",
    year = "2024"
}

@article{Gralla:2019rings,
    author = "Gralla, Samuel E. and Holz, Daniel E. and Wald, Robert M.",
    title = "{Black Hole Shadows, Photon Rings, and Lensing Rings}",
    eprint = "1906.00873",
    archivePrefix = "arXiv",
    primaryClass = "astro-ph.HE",
    journal = "{Phys. Rev. D}",
    volume = "100",
    pages = "024018",
    year = "2019",
    doi = "10.1103/PhysRevD.100.024018"
}

@article{Tiede:2020tomography,
    author = "Tiede, Paul and Pu, Hung-Yi and Broderick, Avery E. and Gold, Roman and Karami, Mansour and Preciado-L{\'o}pez, Jorge A.",
    title = "{Spacetime Tomography Using the Event Horizon Telescope}",
    eprint = "2002.05735",
    archivePrefix = "arXiv",
    primaryClass = "astro-ph.HE",
    journal = "{Astrophys. J.}",
    volume = "892",
    pages = "132",
    year = "2020",
    doi = "10.3847/1538-4357/ab744c"
}

@article{Chael:2021innershadow,
    author = "Chael, Andrew and Johnson, Michael D. and Lupsasca, Alexandru",
    title = "{Observing the Inner Shadow of a Black Hole: A Direct View of the Event Horizon}",
    eprint = "2106.00683",
    archivePrefix = "arXiv",
    journal = "{Astrophys. J.}",
    volume = "918",
    pages = "6",
    year = "2021",
    doi = "10.3847/1538-4357/ac09ee"
}

@article{Gralla:2020shape,
    author = "Gralla, Samuel E. and Lupsasca, Alexandru and Marrone, Daniel P.",
    title = "{The Shape of the Black Hole Photon Ring: A Precise Test of Strong-Field General Relativity}",
    eprint = "2008.03879",
    archivePrefix = "arXiv",
    primaryClass = "gr-qc",
    journal = "{Phys. Rev. D}",
    volume = "102",
    pages = "124004",
    year = "2020",
    doi = "10.1103/PhysRevD.102.124004"
}

@article{Broderick:2022ringsize,
    author = "Broderick, Avery E. and Tiede, Paul and Pesce, Dominic W. and Gold, Roman",
    title = "{Measuring Spin from Relative Photon-ring Sizes}",
    eprint = "2105.09962",
    archivePrefix = "arXiv",
    primaryClass = "astro-ph.HE",
    journal = "{Astrophys. J.}",
    volume = "927",
    pages = "6",
    year = "2022",
    doi = "10.3847/1538-4357/ac4970"
}

@article{Keeble:2025geom,
    author = "Keeble, Lennox S. and C{\'a}rdenas-Avenda{\~n}o, Alejandro and Palumbo, Daniel C. M.",
    title = "{Inferring Black Hole Spin from Interferometric Measurements of the First Photon Ring: A Geometric Approach}",
    eprint = "2502.20312",
    archivePrefix = "arXiv",
    primaryClass = "astro-ph.HE",
    doi = "10.1103/PhysRevD.111.103042",
    journal = "Phys. Rev. D",
    volume = "111",
    pages = "103042",
    year = "2025"
}

@article{Palumbo:2020symmetry,
    author = "Palumbo, Daniel C. M. and Wong, George N. and Prather, Ben S.",
    title = "{Discriminating Accretion States via Rotational Symmetry in Simulated Polarimetric Images of M87}",
    eprint = "2004.01751",
    archivePrefix = "arXiv",
    primaryClass = "astro-ph.HE",
    journal = "{Astrophys. J.}",
    volume = "894",
    pages = "156",
    year = "2020",
    doi = "10.3847/1538-4357/ab86ac"
}

@article{Palumbo:2024polarimetry,
    author = "Palumbo, Daniel C. M.",
    title = "{Supermassive Black Hole Spin Constraints from Polarimetry in an Equatorial Disk Model}",
    eprint = "2412.06719",
    archivePrefix = "arXiv",
    primaryClass = "astro-ph.HE",
    journal = "{Astrophys. J. Lett.}",
    volume = "978",
    pages = "L4",
    year = "2025",
    doi = "10.3847/2041-8213/ad9bb4"
}

@article{Palumbo:2025spectra,
    author = "Palumbo, Daniel C. M. and Wong, George N. and Ricarte, Angelo",
    title = "{Photon Orbit Signatures in Spectra of Black Hole Accretion Disks}",
    eprint = "2511.03834",
    archivePrefix = "arXiv",
    primaryClass = "astro-ph.HE",
    doi = "10.3847/2041-8213/ae1ba8",
    journal = "Astrophys. J. Lett.",
    volume = "994",
    pages = "L33",
    year = "2025"
}

@article{Gelles:2025spinjet,
    author = "Gelles, Zachary and Chael, Andrew and Quataert, Eliot",
    title = "{Signatures of Black Hole Spin and Plasma Acceleration in Jet Polarimetry}",
    eprint = "2410.00954",
    archivePrefix = "arXiv",
    primaryClass = "astro-ph.HE",
    doi = "10.3847/1538-4357/adb1aa",
    journal = "Astrophys. J.",
    volume = "981",
    pages = "204",
    year = "2025"
}

@article{LIGO:2025gwtc4pop,
    author = "{LIGO Scientific Collaboration} and {Virgo Collaboration} and {KAGRA Collaboration}",
    title = "{GWTC-4.0: Population Properties of Merging Compact Binaries}",
    eprint = "2508.18083",
    archivePrefix = "arXiv",
    primaryClass = "astro-ph.HE",
    doi = "10.3847/2041-8213/ae771e",
    journal = "Astrophys. J. Lett.",
    volume = "1005",
    pages = "L51",
    year = "2026"
}

@article{Varma:2019nrsur7dq4,
    author = "Varma, Vijay and Field, Scott E. and Scheel, Mark A. and Blackman, Jonathan and Gerosa, Davide and Stein, Leo C. and Kidder, Lawrence E. and Pfeiffer, Harald P.",
    title = "{Surrogate Models for Precessing Binary Black Hole Simulations with Unequal Masses}",
    eprint = "1905.09300",
    archivePrefix = "arXiv",
    primaryClass = "gr-qc",
    doi = "10.1103/PhysRevResearch.1.033015",
    journal = "Phys. Rev. Research",
    volume = "1",
    pages = "033015",
    year = "2019"
}

@article{EHT:2022sgra,
    author = "{Event Horizon Telescope Collaboration}",
    title = "{First Sagittarius A* Event Horizon Telescope Results. I. The Shadow of the Supermassive Black Hole in the Center of the Milky Way}",
    eprint = "2311.08680",
    archivePrefix = "arXiv",
    primaryClass = "astro-ph.HE",
    doi = "10.3847/2041-8213/ac6674",
    journal = "Astrophys. J. Lett.",
    volume = "930",
    pages = "L12",
    year = "2022"
}

@article{Marinucci:2014mcg63015,
    author = "Marinucci, A. and Matt, G. and Miniutti, G. and Guainazzi, M. and Parker, M. L. and Brenneman, L. and Fabian, A. C. and Kara, E. and Arevalo, P. and Ballantyne, D. R. and others",
    title = "{The Broadband Spectral Variability of MCG--6-30-15 Observed by NuSTAR and XMM-Newton}",
    eprint = "1404.3561",
    archivePrefix = "arXiv",
    primaryClass = "astro-ph.HE",
    doi = "10.1088/0004-637X/787/1/83",
    journal = "Astrophys. J.",
    volume = "787",
    pages = "83",
    year = "2014"
}

@article{Jiang:2019highdensity,
    author = "Jiang, Jiachen and Fabian, Andrew C. and Dauser, Thomas and Gallo, Luigi and Garc{\'i}a, Javier A. and Kara, Erin and Parker, Michael L. and Tomsick, John A. and Walton, Dominic J. and Reynolds, Christopher S.",
    title = "{High Density Reflection Spectroscopy -- II. The Density of the Inner Black Hole Accretion Disc in AGN}",
    eprint = "1908.07272",
    archivePrefix = "arXiv",
    primaryClass = "astro-ph.HE",
    doi = "10.1093/mnras/stz2326",
    journal = "Mon. Not. Roy. Astron. Soc.",
    volume = "489",
    pages = "3436--3455",
    year = "2019"
}

@article{Reynolds:2014einsteincross,
    author = "Reynolds, Mark T. and Walton, Dominic J. and Miller, Jon M. and Reis, Rubens C.",
    title = "{A Rapidly Spinning Black Hole Powers the Einstein Cross}",
    eprint = "1408.1934",
    archivePrefix = "arXiv",
    primaryClass = "astro-ph.HE",
    doi = "10.1088/2041-8205/792/1/L19",
    journal = "Astrophys. J. Lett.",
    volume = "792",
    pages = "L19",
    year = "2014"
}

@article{Draghis:2025cygx1,
    author = "Draghis, Paul A. and Miller, Jon M. and Kara, Erin and Costantini, Elisa and Adegoke, Oluwashina and Garcia, Javier A.",
    title = "{A XRISM View of Relativistic Reflection in Cygnus X-1}",
    eprint = "2511.17338",
    archivePrefix = "arXiv",
    primaryClass = "astro-ph.HE",
    doi = "10.3847/2041-8213/ae2276",
    journal = "Astrophys. J. Lett.",
    volume = "995",
    number = "1",
    pages = "L12",
    year = "2025"
}

@article{Wilkins:2026mcg6,
    author = "Wilkins, D. R. and Brenneman, L. W. and Ogorzalek, A. and Fabian, A. C. and Behar, E. and Boissay-Malaquin, R. and Garcia, J. A. and Hoffman, E. B. and Jur{\'a}{\v{n}}ov{\'a}, A. and Rogantini, D.",
    collaboration = "XRISM",
    title = "{Time-resolved XRISM Spectroscopy Reveals the Evolution and Structure of the Corona in MCG-6-30-15}",
    eprint = "2604.09761",
    archivePrefix = "arXiv",
    primaryClass = "astro-ph.HE",
    doi = "10.3847/1538-4357/ae5e56",
    journal = "Astrophys. J.",
    volume = "1003",
    number = "1",
    pages = "103",
    year = "2026"
}

@article{Lupsasca:2024xhq,
    author = "Lupsasca, Alexandru and C{\'a}rdenas-Avenda{\~n}o, Alejandro and Palumbo, Daniel C. M. and Johnson, Michael D. and Gralla, Samuel E. and Marrone, Daniel P. and Galison, Peter and Tiede, Paul and Keeble, Lennox",
    title = "{The Black Hole Explorer: photon ring science, detection, and shape measurement}",
    eprint = "2406.09498",
    archivePrefix = "arXiv",
    primaryClass = "gr-qc",
    doi = "10.1117/12.3019437",
    journal = "Proc. SPIE Int. Soc. Opt. Eng.",
    volume = "13092",
    pages = "130926Q",
    year = "2024"
}

@article{Plunkett:2026aiq,
    author = "Plunkett, Cailin and Heinzel, Jack and Wolfe, Noah E. and Gerosa, Davide and Vitale, Salvatore",
    title = "{Spinformation: do gravitational-wave events carry information beyond effective spins?}",
    eprint = "2610.18973",
    archivePrefix = "arXiv",
    primaryClass = "gr-qc",
    month = "10",
    year = "2026"
}

@article{LIGO:2026gwtc5pop,
    author = "{LIGO Scientific Collaboration} and {Virgo Collaboration} and {KAGRA Collaboration}",
    title = "{GWTC-5.0: Population Properties of Merging Compact Binaries}",
    eprint = "2605.27226",
    archivePrefix = "arXiv",
    primaryClass = "astro-ph.HE",
    year = "2026"
}

@article{Payne:2022gw200129,
    author = "Payne, Ethan and Hourihane, Sophie and Golomb, Jacob and Udall, Rhiannon and Davis, Derek and Chatziioannou, Katerina",
    title = "{Curious Case of GW200129: Interplay between Spin-Precession Inference and Data-Quality Issues}",
    journal = "Phys. Rev. D",
    volume = "106",
    pages = "104017",
    doi = "10.1103/PhysRevD.106.104017",
    eprint = "2206.11932",
    archivePrefix = "arXiv",
    year = "2022"
}

@article{Zdziarski:2026xrism,
    author = "Zdziarski, Andrzej A. and Chand, Swadesh and Szanecki, Micha{\l} and Dewangan, Gulab and De Marco, Barbara",
    title = "{Model Dependence of XRISM Black Hole Spin Constraints in Cyg X-1}",
    journal = "Astrophys. J. Lett.",
    volume = "1005",
    pages = "L78",
    doi = "10.3847/2041-8213/ae82fa",
    eprint = "2605.24664",
    archivePrefix = "arXiv",
    year = "2026"
}

@article{SiskReynes:2026demographics,
    author = "Sisk-Reyn{\'e}s, J{\'u}lia M. and Reynolds, Christopher S. and Matthews, James H. and Walton, Dominic J. and Piotrowska, Joanna M. and Steiner, James F. and Garc{\'i}a, Javier A. and Ricarte, Angelo",
    title = "{Spin Demographics of Active Supermassive Black Holes: Updated Estimates from X-Ray Reflection and Future Opportunities}",
    doi = "10.3390/galaxies14030050",
    journal = "Galaxies",
    volume = "14",
    pages = "50",
    year = "2026"
}

@article{Garcia:2026quality,
    author = "Garc{\'i}a, Javier A. and Connors, Riley and Brenneman, Laura W. and Steiner, James F.",
    title = "{Black Hole Spin Measurements from X-Ray Reflection Spectroscopy: Quality Criteria and Community Recommendations}",
    doi = "10.3390/galaxies14040071",
    journal = "Galaxies",
    volume = "14",
    pages = "71",
    year = "2026"
}

@article{Biscoveanu:2026decade,
    author = "Biscoveanu, Sylvia",
    title = "{The First Decade of Gravitational-Wave Measurements of Black Hole Spins}",
    eprint = "2606.06209",
    archivePrefix = "arXiv",
    primaryClass = "gr-qc",
    doi = "10.3390/galaxies14040077",
    journal = "Galaxies",
    volume = "14",
    pages = "77",
    year = "2026"
}

@article{Isi:2026ringdown,
    author = "Isi, Maximiliano",
    title = "{Black Hole Spins from Ringdown Gravitational Waves}",
    journal = "Galaxies",
    year = "2026",
    note = "submitted"
}

@article{Palumbo:2026intensity,
    author = "Palumbo, Daniel C. M.",
    title = "{A Brief Review of Spin Signatures in Time-Averaged Total Intensity Images of LLAGN Accretion Flows}",
    doi = "10.3390/galaxies14040080",
    journal = "Galaxies",
    volume = "14",
    pages = "80",
    year = "2026"
}

@article{Wong:2026polarimetry,
    author = "Wong, George N. and Palumbo, Daniel C. M. and Gelles, Zachary and Chael, Andrew",
    title = "{Signatures of Black Hole Spin in Horizon-Scale Polarimetry}",
    doi = "10.3390/galaxies14050085",
    journal = "Galaxies",
    volume = "14",
    pages = "85",
    year = "2026"
}

\PublishersNote{}
\isPreprints{}{
\end{adjustwidth}
} 
\end{document}